\documentclass[%
 reprint,
 amsmath,amssymb,
 aps,
 pra,
]{revtex4-2}
\usepackage{xcolor}
\usepackage{graphicx}
\usepackage{dcolumn}
\usepackage{bm}
\usepackage{physics}
\usepackage{hyperref}

\graphicspath{ {./figures/} }
\begin{document}
\newcommand{\tjm}[1]{{\textcolor{red}{[TJM: #1]}}}
\newcommand{\vyc}[1]{{\textcolor{blue}{[VYC: #1]}}}

\preprint{APS/123-QED}

\title{Meissner-Rabi response of a superconducting qubit}
\author{Vincent Cai}
\email[]{vc9839@alumni.princeton.edu}
\author{Thomas J. Maldonado}
\author{Hakan E. Türeci}
\author{Alejandro W. Rodriguez}
\affiliation{%
Department of Electrical and Computer Engineering, Princeton University, Princeton, NJ 08544, USA}

\date{\today}

\begin{abstract}
Coherent manipulation of superconducting quantum circuits necessitates predictive models for their dynamic electromagnetic properties, yet a unified framework capturing both the Meissner effect and Rabi oscillations remains absent from the literature. We introduce a self-consistent minimal model incorporating both phenomena and simulate their interplay in a charge qubit under weak periodic dipole driving.    
\end{abstract}

\maketitle


The electromagnetic properties of superconducting materials have long captured the interest of the condensed matter physics community~\cite{kamerlinghonnes1911further}.
Arguably one of the most well-studied and defining characteristics of the superconducting state is the Meissner effect \cite{Meissner1933,FossheimSudboSuperconductivity}, whereby the persistent currents of a superconductor expel external magnetic fields. The origins and consequences of vanishing electrical resistance can be consistently accounted for by the microscopic theory of phonon-mediated electron pairing proposed by Bardeen, Cooper, and Schrieffer (BCS)~\cite{bcs}, yet phenomenological models like those introduced by the London brothers \cite{london}, Ginzburg, and Landau \cite{gl} remain the standard when designing and modeling the electromagnetic properties of superconducting devices, such as the superconducting circuits comprising modern-day quantum computers \cite{feynman1965schrodinger,bouchiat_quantum_1998,makhlin2001,ClarkeWilhelm2008,Josephson1962PossibleNE}.



Conversely, the framework of circuit quantum electrodynamics (cQED) \cite{blaiscqed}—drawing heavily from advances in the field of atomic, molecular, and optical (AMO) physics—treats superconducting circuits as artificial atoms capable of being driven through coherent Rabi oscillations \cite{cavityqed,bouchiat_quantum_1998}. The charge qubit, a common example of a superconducting circuit, adds a Josephson junction in series with a capacitor, which can be modeled as a weakly anharmonic oscillator whose quantized spectrum yields an electromagnetic dipole moment between the first two energy states, thus acting like an atom that can be excited via interactions with electromagnetic radiation \cite{feynman1965schrodinger,bouchiat_quantum_1998,makhlin2001,ClarkeWilhelm2008,Josephson1962PossibleNE}. 

Despite the foundational nature of both Meissner screening and Rabi oscillations, a unified model capable of simulating them simultaneously for an arbitrary superconducting circuit remains elusive. There exist microscopic derivations of the Josephson relations and the charge qubit Hamiltonian \cite{josesphsonradition,martinis2004superconductingqubitsphysicsjosephson}, and while a full microscopic BCS treatment could also theoretically capture both long-range spatial electromagnetic responses and quantized energy dynamics, doing so is highly complex and computationally infeasible. In order to utilize a microscopic theory, a localized electron wavefunction basis must be defined with the spatial resolution on the length scale of the bulk crystal's interatomic spacing, over the length scale of the London penetration depth, a length scale mismatch \cite{kittel2018introduction} that makes the Hilbert space intractably large. On the other hand, standard phenomenological models like the London equations have the ability to efficiently model spatially resolved electrodynamics, yet simply lack the required quantum degrees of freedom for Rabi oscillations. 

By treating a superconducting charge qubit as a many-body system of charged, spinless bosons, we introduce a unified model that captures both the London and Rabi responses. We take inspiration from existing models the cold atoms community has used for Bose-Einstein condensates \cite{griffin1996bose,fragmentation,multiconfigurationaltimedependenthartree}, and apply them in the solid-state setting of superconducting circuits, exploiting Bose-Einstein statistics to greatly reduce the quantum degrees of freedom necessary to model a quantum many-body system with spatial resolution of electromagnetics. The paper is structured in the following way. In Sec. \ref{sec:model}, we outline the theoretical framework. In Sec. \ref{sec:numerics}, we validate the model through numerical simulations of the dynamic interplay between the Meissner effect and Rabi oscillations in a superconducting charge qubit, under the approximation of a weak drive and approximately time-invariant matter density. In Sec. \ref{sec:outlook}, we conclude our study with an outlook toward future applications of our model and a review of the technical challenges brought by more realistic system sizes and material parameters.

    
    
\section{Model}\label{sec:model}

\subsection{Field theory}
The fundamental assumption of our model is that the Cooper pairs can be treated as spinless bosons of charge \(q\) and mass \(m\) and thus described by the scalar field \(\Psi\) coupled to a \(U(1)\) gauge field \((V,\,\mathbf{A})\). In the presence of an external static charge background $\rho_\mathrm{n}$ and external current $\mathbf{J}_\mathrm{n}$, the Lagrangian for non-relativistic scalar quantum electrodynamics (QED) reads
\begin{equation}
    \mathcal{L} =  \Psi^\dagger \left[i\hbar D_t+ \frac{\hbar^2}{2m} \mathbf{D}^2\right]\Psi +\frac{\epsilon_{0}}{2}\mathbf{E}^2 - \frac{1}{2\mu_0}\mathbf{B}^2 - \rho_\mathrm{n} V + \mathbf{J}_\mathrm{n} \cdot \mathbf{A} \label{eq:lagrangian}.
\end{equation}
Minimal coupling follows from the covariant derivatives
\begin{subequations}
    \begin{align}
        D_t & \equiv \partial_t + (iq/\hbar)V\\
        \mathbf{D} & \equiv \grad - (iq/\hbar)\mathbf{A},
    \end{align}
\end{subequations}
the electric and magnetic fields are given by
\begin{subequations}
\begin{align}
    \mathbf{E} &= -\grad V - \dot{\mathbf{A}}\\
    \mathbf{B} &= \curl \mathbf{A},
\end{align}
\end{subequations}
and the local \(U(1)\) symmetry yields the Noether current
\begin{subequations}
    \begin{align}
        \rho_\mathrm{s} &\equiv q \Psi^\dagger\Psi \label{eq:superconductingcharge}\\
        \mathbf{J}_\mathrm{s} &\equiv \frac{q\hbar}{m}\Im\left[\Psi^\dagger \mathbf{D} \Psi\right].\label{eq:supercurrent}
    \end{align}
\end{subequations}
For future reference, we define the total charge density \(\rho = \rho_\mathrm{n} + \rho_\mathrm{s}\) and current density \(\mathbf{J} = \mathbf{J}_\mathrm{n} + \mathbf{J}_\mathrm{s}\) as the sum of the normal and superconducting components.
Performing a Legendre transformation in the Coulomb gauge gives the Hamiltonian 
\begin{align}
    H = \int \Bigg[&\frac{\hbar^2}{2m}\left(\mathbf{D}\Psi\right)^\dagger \cdot\mathbf{D}\Psi+ \frac{\epsilon_0}{2}\mathbf{E}_\perp^2 + \frac{1}{2\mu_0}\mathbf{B}^2 \nonumber \\
    & + \frac{1}{2\epsilon_0}\rho\left(G*\rho\right) - \mathbf{J}_\mathrm{n}\cdot\mathbf{A}_\perp \Bigg] d^3x,
\end{align}
where $G(\mathbf{x}-\mathbf{x'})$ satisfies $-\laplacian G(\mathbf{x}-\mathbf{x'}) = \delta^{(3)}(\mathbf{x} - \mathbf{x'})$, and $\mathbf{E}_\perp$ and $\mathbf{A}_\perp$ are the divergence-free components of $\mathbf{E}$ and $\mathbf{A}$. Defining the transverse vector delta function $\delta^{(3)}_\perp(\mathbf{x} - \mathbf{x'})$,
\begin{align}
    \delta^{(3)}_\perp(\mathbf{x}-\mathbf{x}') = \int \frac{d^3\mathbf{k}}{(2\pi)^3}\left(1-\frac{{\mathbf{k}}{\mathbf{k}^\top}}{||\mathbf{k}||^2}\right)e^{i\mathbf{k}\cdot(\mathbf{x}-\mathbf{x}')} 
\end{align}
the divergence-free components are defined by:
\begin{align}
    \mathbf{A}_\perp = \delta^{(3)}_\perp * \mathbf{A}\\
    \mathbf{E}_\perp = \delta^{(3)}_\perp * \mathbf{E}
\end{align}
Canonical quantization is imposed by the equal time canonical commutation relations 
\begin{subequations}
    \begin{align}
        \commutator{\Psi(\mathbf{x})}{\Psi^\dagger(\mathbf{x'})} &= \delta^{(3)}(\mathbf{x}-\mathbf{x'})\\
        \commutator{\mathbf{A}_{\perp,i}(\mathbf{x})}{-\epsilon_0 \mathbf{E}_{\perp,j}(\mathbf{x}')} &= i\hbar \delta^{(3)}_{\perp ij}(\mathbf{x}-\mathbf{x'}).
    \end{align}
\end{subequations}
with all operators \(O\) obeying Heisenberg's equations of motion \(\dot{O} = [O,H]/(i\hbar)\).
\begin{figure}[htbp]
    \centering
    \includegraphics[width=0.95\columnwidth]{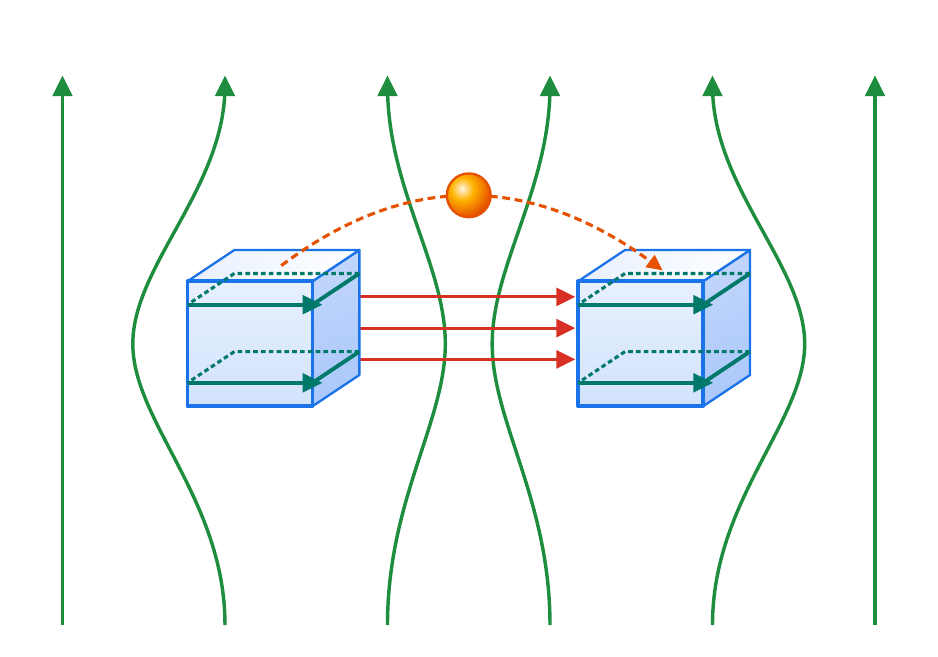} 
    \caption{3D schematic of two superconducting islands separated by a junction. Vertical magnetic field lines (green) are expelled from the
     bulk (Meissner effect) via screening currents, while charged bosons (orange sphere) hop across the junction (Josephson-mediated Rabi oscillations) in the presence of the drive's
     electric field (red lines).}
     \label{fig:meissner_rabi}
\end{figure}

\begin{figure*}[t]
    \centering
    \includegraphics[width=1\linewidth]{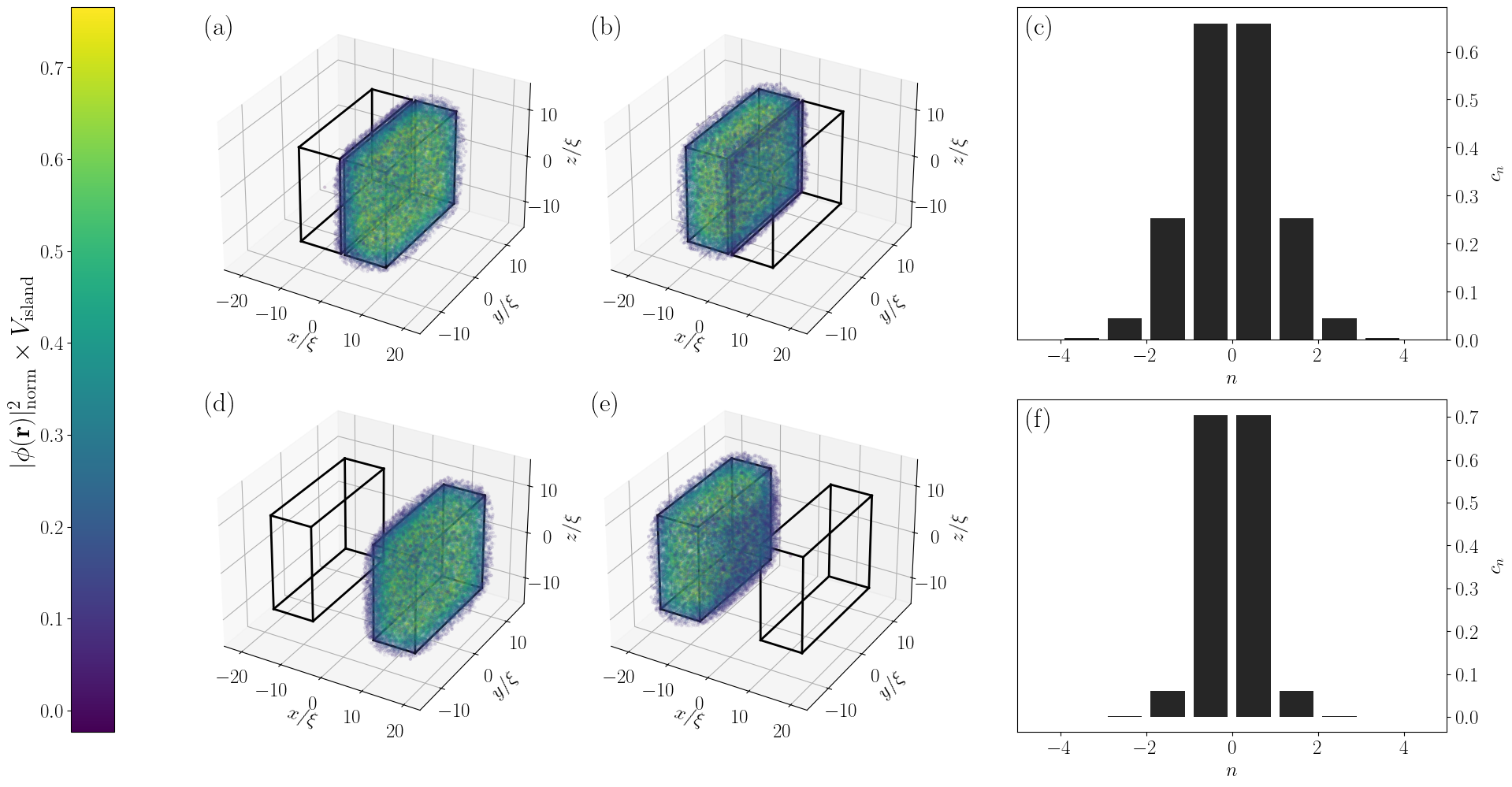}
    \caption{
    Numerical solutions of the ground state optimization problem for two rectangular prisms, with dimensions $10 \times 20 \times 20$ in the $x$, $y$, and $z$ directions, respectively, with separation of (a)--(c) $1$, and (d)--(f) $15$. The first column (a) and (d) show the left spatial mode $\phi_L(x)$, and the second column (b) and (e) show the right spatial mode $\phi_R(x)$. They plot the normalized modes, multiplied by the volume of a single island, $V_\mathrm{island}$. The third column (c) and (f) show the squared magnitude of the normalized coefficients with respect to the charge imbalance $n$. $E_\mathrm{J}/E_\mathrm{C}$ is $2.88$ and $0.378$, for the top and bottom rows, respectively. All length scales are in units of healing length $\xi$. The plots of the mode profiles were generated by sampling values at various points in 3D at random, ignoring any values under a threshold of 0.0025. }
    \label{fig:modesandcoeffs}

    
\end{figure*}

\subsection{Electrostatics}
With a Josephson junction geometry in mind, we simplify our analysis by projecting the matter field onto a two-mode subspace. We expand the field operator 
\begin{equation}
    \Psi(\mathbf{x},t) \approx \sum_{j=\mathrm{L,R}} \phi_j(\mathbf{x})b_j(t)
\end{equation}
over an orthonormal basis of real functions $\phi_j(\mathbf{x})$, representing the spatial mode profiles of bosons on the left and right superconducting islands, where $b_j$ are the corresponding bosonic ladder operators satisfying $[b_i,b^\dagger_j] = \delta_{ij}$. Electrostatic solutions satisfy $\mathbf{A}_\perp = \mathbf{0}$, and are eigenstates of the Hamiltonian
\begin{equation}
    \mathcal{H}_{0} = \sum_{i,j\in\{\mathrm{L,R}\}}\epsilon_{ij}b^\dagger_ib^{}_j + \sum_{i,j,k,l\in\{\mathrm{L,R}\}}U_{ijkl}b^\dagger_ib^\dagger_jb^{}_kb^{}_l
\end{equation}
with coefficients given by the spatial integrals
\begin{subequations}
    \begin{align}
        \epsilon_{ij}&\equiv\int \phi_i^* \left(\,-\frac{\hbar^2}{2m} \grad^2 + \frac{q}{\epsilon_0}\,G*\rho_n\right)\phi_j\,d^3x  \\
        U_{ijkl} &\equiv \frac{q^2}{2\epsilon_0}\int \phi_i^*\phi_l \left(G *\left(\phi_j^*\phi_k\right)\right) d^3x.
    \end{align}
\end{subequations}
To connect this spatial model to the standard circuit QED formulation, we exploit the local $U(1)$ symmetry to fix the total number of particles per island \(N = (b^\dagger_\mathrm{L} b^{}_\mathrm{L} + b^\dagger_\mathrm{R} b^{}_\mathrm{R})/2 \in \mathbb{Z}/2\). We define the pseudospin operators that satisfy $SU(2)$ commutation relations:
\begin{subequations}
    \begin{align}
        S_x &\equiv \frac{1}{2} (b^\dagger_\mathrm{L} b^{}_\mathrm{R} + b^\dagger_\mathrm{R} b^{}_\mathrm{L}) \\
        S_y &\equiv \frac{1}{2i} (b^\dagger_\mathrm{L} b^{}_\mathrm{R} - b^\dagger_\mathrm{R} b^{}_\mathrm{L}) \\
        S_z &\equiv \frac{1}{2} (b^\dagger_\mathrm{L} b^{}_\mathrm{L} - b^\dagger_\mathrm{R} b^{}_\mathrm{R}),
    \end{align}    
\end{subequations}
which can equivalently be expressed in terms of the number \(n\) and phase \(\varphi\) imbalance between the two islands
\begin{subequations}
    \begin{align}
            S_\pm &= \sqrt{N\left(N+1\right)-n(n\mp1)} e^{\pm i\varphi} \approx Ne^{\pm i\varphi}\label{eq:jpm} \\
            S_z &= n
    \end{align}
\end{subequations}
with \(S_\pm = S_x \pm i S_y\) and $\commutator{\varphi}{n} = i$. When $N$ is small, the Josephson junction is in the so-called finite island regime and exhibits distinct behavior determined by the square root in Equation \eqref{eq:jpm} \cite{finiteisland}. However, to simplify our analysis, we will truncate the matter Hilbert space to a low-energy subspace of small charge imbalances ($\langle n \rangle \ll N$), such that wavefunctions for this electrostatic matter Hamiltonian can be expressed as:
\begin{align}
\ket{\psi_\mathrm{M}} &= \sum_n c_n \ket{n}
\end{align}
over a finite range of $n$ around $n = 0$, in the charge imbalance basis $\ket{n}$, defined by:
\begin{align}
\ket{n} \propto \left(b^{\dagger}_\mathrm{L}\right)^{n_\mathrm{L}} \left(b^{\dagger}_\mathrm{R}\right)^{n_\mathrm{R}}   \ket{\mathrm{vac}} \hspace{.1in} \text{for} \hspace{.1in} n = \frac{1}{2}(n_\mathrm{L} - n_\mathrm{R})
\end{align}
where $(n_\mathrm{R} + n_\mathrm{L})/2 = N$. Thus, we are working under the assumption that the coefficient distribution of $c_n$ for low energy states will be highly localized around zero charge imbalance. The discrete matter Hamiltonian then neatly reduces to the familiar form of an effective charge qubit \cite{transmon}:
\begin{align}
    \mathcal{H}_{0} \approx E_C n^2 - E_J \cos\varphi + \mathcal{E}_0 \label{eq:twomodehamiltonian}
\end{align}
where $E_C$, $E_J$, and $\mathcal{E}_0$ are derived directly from the geometric integral coefficients $\epsilon_{ij}$ and $U_{ijkl}$. Minimizing \(\langle \mathcal{H}_{0}\rangle\) with respect to both the coefficients \(\{c_n\}\) and modes \(\phi_i\) yields the results in Fig.~\ref{fig:modesandcoeffs}.

\subsection{Electrodynamics}
To capture the coupled dynamics of the fields and the qubit, we model the time evolution using a Dirac-Frenkel action \cite{diracfrankel} in order to construct an effective action with a tractable set of degrees of freedom to vary:
\begin{equation}
    S = \int dt \bra{\psi}\left(H- i\hbar \partial_t \right)\ket{\psi}
\end{equation}
We assume a product state ansatz for the light and matter, $\ket{\psi} = \ket{\psi_\mathrm{L}} \otimes \ket{\psi_\mathrm{M}}$. The light is described by a coherent state parameterized by the classical expectations of the fields, which we will define as real vector fields 
$    \langle\mathbf{A}_\perp\rangle = \bra{\psi_\mathrm{L}} {\mathbf{A}}_\perp \ket{\psi_\mathrm{L}}$ and 
$\langle\mathbf{E}_\perp\rangle = \bra{\psi_\mathrm{L}} {\mathbf{E}}_\perp \ket{\psi_\mathrm{L}}$:
\begin{equation}
    \ket{\psi_\mathrm{L}} = \mathrm{exp}\left({-\epsilon_0\frac{i}{\hbar}\int d^3x \left[ \langle\mathbf{E}_{\perp}\rangle\cdot \mathbf{A}_\perp -
     \langle\mathbf{A}_\perp\rangle \cdot \mathbf{E}_\perp\right]} \right)\ket{\mathrm{vac}}\label{eq:LightAnsatz}
\end{equation}
For the matter, we again assume an arbitrary superposition within the truncated charge imbalance basis with time-dependent coefficients $\ket{\psi_\mathrm{M}} = \sum_{n} c_n(t) \ket{n}$. Taking variations of the action with respect to the free parameters $ \langle\mathbf{A}_{\perp}\rangle$, $\langle\mathbf{E}_{\perp}\rangle$, and $c_n$ yields the coupled equations of motion:
\begin{subequations}
    \begin{align}
        \square\langle \mathbf{A}_\perp\rangle &= \mu_0 \delta^{(3)}_{\perp} * \langle \mathbf{J}\rangle \label{eq:maxwells}\\
        i\hbar \dot{c}_n &= \sum_{n'}\mathcal{H}_{n,n'} (t) c_{n'} \label{eq:schrodinger}
    \end{align}
\end{subequations}
The time-dependent Hamiltonian matrix elements $\mathcal{H}_{n,n'} = \bra{n}\mathcal{H}(t)\ket{n'}$ are governed by $\mathcal{H}(t) = \mathcal{H}_{0} + \delta \mathcal{H}(t)$, where the drive captures the coupling to the classical vector potential:
\begin{align}
    \delta \mathcal{H}(t) &= \sum_{i,j\in \{\mathrm{L},\mathrm{R}\}} \delta \epsilon_{ij} b_{i}^\dagger b_j\\
    \delta \epsilon_{ij} & \equiv \frac{q}{2m} \int \phi_i^* \left(\{i\hbar\grad, \langle\mathbf{A}_\perp\rangle\} +q \langle\mathbf{A}_\perp\rangle^2 \right)\phi_j d^3x
\end{align}
where the braces denote the anti-commutator.

\begin{figure*}[t!]
    \centering
    \includegraphics[width=1\linewidth]{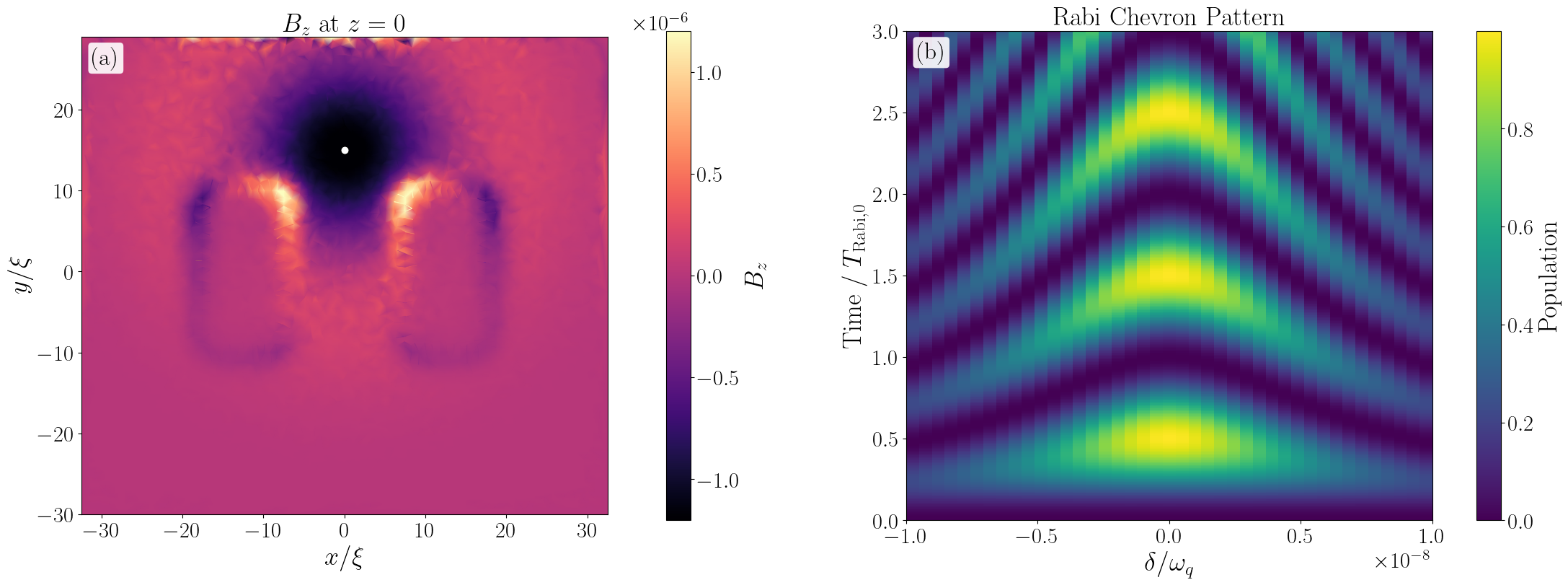}
    \caption{
    Meissner and Rabi responses of a superconducting circuit in 3D, using the same system parameters in Figure \ref{fig:modesandcoeffs}(d-f): two islands of dimensions $10 \times 20 \times 20$, in the $x$, $y$, and $z$ directions, respectively, with separation of $15$. The center of the dipole current source is set at $(x_0,y_0,z_0) = (0,15,0)$, with $M = 1$ and $\sigma = 15$. (a) On-resonance ($\delta = 0$) solution for $B_z$ plotted as heatmap, for a slice in the $z=0$ plane. The plot takes all mesh nodes within $1$ length unit of the $z=0$ plane, and projects their $(x,y)$ coordinate in the plane. All length scales in units of healing length $\xi$. (b) Rabi-Chevron heatmap, plotting excited state $\ket{e}$ population as a function of time and detuning. Time is in units of zero detuning Rabi period, denoted as $T_{\mathrm{Rabi},0}$. Computed $\mathcal{A}_{1,\mathrm{TLS}}$ for values of $\delta / \omega_q$, in increments of $5 \times 10^{-10}$ from $-10^{-8}$ to $10^{-8}$, and for each value, computed the population over time from Equation \eqref{eq:popovertime}. } 
    \label{fig:londonrabi}
\end{figure*}
\subsection{Meissner and Rabi Responses}
We now consider the system driven by a sinusoidal external current $\mathbf{J}_{\mathrm{n}}(\mathbf{x},t) = \mathbf{j}_0(\mathbf{x}) \sin(\omega_d t)$. To decouple the equations of motion and linearize Equation \eqref{eq:maxwells}, we apply a zeroth-order Born approximation to the matter state. 
Assuming the external drive is relatively weak, the state $\ket{\psi_\mathrm{M}}$ remains strongly localized near the ground state, such that the expected Cooper pair density $\bra{\psi_\mathrm{M}}\Psi^\dagger\Psi\ket{\psi_\mathrm{M}}$ is approximately time-independent, an approximation which furthermore implies that there is negligible dynamic backaction from the matter on the electromagnetic field. Furthermore, assuming symmetric coefficient distributions, the canonical momentum contribution to the supercurrent vanishes. 

Therefore, under these assumptions, the time and space dependence of the magnetic vector potential are separable. So, defining $\langle\mathbf{A}_\perp\rangle(\mathbf{x},t) = \mathbf{A}_{0}(\mathbf{x})\mathrm{sin}(\omega_dt)$, the equation of motion reads:
\begin{equation}
-\left(\nabla^2 + \frac{\omega_d^2}{c^2}\right)\mathbf{A}_{0} + \frac{\mu_0 q^2}{m}\bra{\psi_\mathrm{M}} \Psi^\dagger \Psi \ket{\psi_\mathrm{M}}\mathbf{A}_{0} = \mu_0\delta_\perp^{(3)} * \mathbf{j}_0 \label{eq:helmholtzeq}
\end{equation}
Assuming exact cancellation of the ionic background such that $\bra{\psi_\mathrm{M}}\Psi^\dagger \Psi\ket{\psi_\mathrm{M}} = n_s$ deep in the bulk, we obtain the steady-state spatial profile, resembling the London equations:
\begin{subequations}
    \begin{align}
        \laplacian \mathbf{A}_{0} &= \left(\frac{1}{\lambda_L^2} - \frac{\omega_d^2}{c^2}\right)\mathbf{A}_{0} \label{eq:londoneq} \\
        \lambda_L &= \sqrt{\frac{m}{\mu_0n_sq^2}}
    \end{align}
\end{subequations}
yielding an effective London penetration depth
\begin{equation}
\lambda_{L,\mathrm{eff}} = c / \sqrt{\omega_p^2-\omega_d^2} \label{eq:efflondon}
\end{equation}
requiring $\omega_d < \omega_p$ for Meissner screening, with \(\omega_p\equiv c/\lambda_\mathrm{L}\) the plasma frequency.
With the spatial profile of $\langle\mathbf{A}_{\perp}\rangle$ established, we insert it back into the matter equation of motion (Equation \eqref{eq:schrodinger}). For our sinusoidal drive, the terms of Hamiltonian matrix can be grouped in terms of frequency, yielding a DC, first harmonic, and second harmonic term:
\begin{equation}
    \mathcal{H}(t) = \mathcal{H}_{\mathrm{0}} + \mathcal{A}_1 \sin(\omega_d t) + 2\mathcal{A}_2 \sin^2(\omega_d t) \label{eq:perturbedhamiltonian}
\end{equation}
for operators $\mathcal{A}_1$ and $\mathcal{A}_2$, which depend on $\langle\mathbf{A}_{\perp}\rangle$.
We will consider small drive magnitudes, where the linear ($\mathcal{A}_1$) term in $\delta\mathcal{H}(t)$ dominates.
Truncating the matter Hilbert space to the lowest two eigenenergies of $\mathcal{H}_{0}$, $\ket{g}$ and $\ket{e}$, maps the system to a driven Two-Level System (TLS):
\begin{align}
    \mathcal{H}_{\mathrm{TLS}} &= \frac{\hbar \omega_q}{2} \sigma_z + \mathcal{A}_{1,\mathrm{TLS}}\sin(\omega_d t) \label{eq:singlefreqtlshamiltonian}\\
    \mathcal{A}_{1,\mathrm{TLS}} &= 
    \begin{pmatrix}
        \bra{e}\mathcal{\mathcal{A}}_1\ket{e} & \bra{e}\mathcal{\mathcal{A}}_1\ket{g} \\
        \bra{g}\mathcal{\mathcal{A}}_1\ket{e} & \bra{g}\mathcal{\mathcal{A}}_1\ket{g}
    \end{pmatrix} \nonumber \\
    &= \mathcal{A}_{1,I} {I}_2 + \mathcal{A}_{1,x} \sigma_x + \mathcal{A}_{1,y} \sigma_y + \mathcal{A}_{1,z} \sigma_z \label{eq:A1TLSdecomposition}
\end{align}
which drives Rabi oscillations between states $\ket{e}$ and $\ket{g}$. Defining the detuning $\delta = \hbar(\omega_q - \omega_d)$, the Rabi frequency and excited state population over time can be expressed in terms of Pauli decomposition coefficients of $\mathcal{A}_\mathrm{1,TLS}$ and $\delta$, assuming negligible detuning from the $\mathcal{A}_{1,z}$ term. For TLS wavefunction starting in the ground state at $t=0$, $\ket{\psi(t)} = e^{-i\mathcal{H}_{\mathrm{TLS}}t/\hbar}\ket{g}$, we can solve for the population over time using the rotating wave approximation (RWA):

\begin{align}
     |\bra{e}\ket{\psi}|^2 &= \left(\frac{\mathcal{A}_{1,x}^2 + \mathcal{A}_{1,y}^2}{\mathcal{A}_{1,x}^2 + \mathcal{A}_{1,y}^2+ \delta^2}\right)\frac{1-\cos(\Omega_R t)}{2} \label{eq:popovertime}\\
    \Omega_\mathrm{R} &= \frac{1}{\hbar} \sqrt{\mathcal{A}_{1,x}^2 + \mathcal{A}_{1,y}^2+ \delta^2}
\end{align}
for effective Rabi frequency $\Omega_\mathrm{R}$.

\section{Numerical results}\label{sec:numerics}
\subsection{Energy minimization for initial condition}
Here we will investigate a numerical example of a simplified system of two superconducting islands to demonstrate the methods outlined to compute the Meissner and Rabi electromagnetic responses. We consider a $L_x \times L_y \times L_z$ conducting cavity in 3D and two $l_x \times l_y \times l_z$ superconducting islands separated by a distance $d$. To find the modes $\phi_L, \phi_R$, and ground state coefficients $c_n$, we discretize the finite domain of the cavity with a simplicial mesh, and evaluate all integrals over the modes using the Finite Element Method (FEM). We used quadratic scalar nodal basis functions to represent scalar functions $\phi_L$ and $\phi_R$. We impose Dirichlet boundary conditions on the modes and Green's functions at the boundaries of the cavity. \\
\indent
Figure \ref{fig:modesandcoeffs} shows the numerical solutions for $\phi_\mathrm{L}$, $\phi_\mathrm{R}$, and $c_n$, minimizing the ground state expectation of the matter Hamiltonian, $\langle \mathcal{H}_0\rangle$. The modes are very localized around their corresponding island, as expected, although there is visibly nontrivial probability density outside the boundaries of the island, crossing into the other island. When the distance $d$ between the islands is increased, the coefficient distribution becomes more peaked in the charge imbalance basis, representing a greater energetic cost of Cooper pair tunneling, and correspondingly lower $E_\mathrm{J} / E_\mathrm{C}$ ($E_\mathrm{J} / E_\mathrm{C} = 2.88$ for the top row, and $0.378$ for the bottom row of Figure \ref{fig:modesandcoeffs}). This represents a crossing from the transmon to Cooper pair box regime by varying a single geometric parameter \cite{transmon,mesoscopic}.\\
\indent
The numerics performed in this paper use a set of dimensionless, rescaled units. Length is expressed in units of the electrohydrostatic healing length $\xi$ \cite{pressurepaper}, magnetic vector potential in units of $\hbar/(q\xi)$, current density in units of $\hbar/(\mu_0q\xi^3)$, and energy in units of $q^2n_s\xi^2/(2\epsilon_0)$. The optimization objective for the ground state expectation in three dimensions, written in terms of these rescaled unitless quantities, depends on $n_s\xi^3$ (see supplemental material), which we will set to $n_s\xi^3 = 3.37 \times 10^{-3}$, that of aluminum \cite{pressurepaper}.

\subsection{Numerical Solutions for Electrodynamics}
Given $\omega_d$, Equation \eqref{eq:helmholtzeq} is numerically solved in its weak form with FEM using a Nedelec basis to obtain $\langle\mathbf{A}_{\perp}\rangle$. We will define our current source to have the following form: 
\begin{align}
    {\mathbf{j}}_{0}(\mathbf{x}) = M\, \curl \exp{-\frac{(\mathbf{x}-\mathbf{x}_0)^2}{2\sigma^2}}(\hat{\mathbf{x}}+\hat{\mathbf{y}}+\hat{\mathbf{z}})
\end{align}
which is already divergence free. For tunable parameters $\sigma$ and $M$ that tune the localization and magnitude of an effective oscillating dipole current source, centered at $(x_0,y_0,z_0)$. Although London penetration depth is usually around two orders of magnitude greater than $\xi$, we set it to $\lambda_L = 3\xi$ in this simulation, for both demonstration purposes (for a more visible Meissner effect) and the difficulty of numerically optimizing accurate and well converged steady state solutions for a system with very large superconducting islands. The numerical solutions to the steady state problem yields $\mathcal{H}_{0}$, as well as the first two eigenstates $\ket{g}$ and $\ket{e}$, in the discrete charge imbalance basis. Therefore, the $2 \times 2$ matrix $\mathcal{A}_\mathrm{1,TLS}$ can be computed, and the Rabi frequency and excited state population over time can be found. \\
\indent
Figure \ref{fig:londonrabi}(a) shows the numerical solutions for the z-component of $\mathbf{B} = \curl\langle \mathbf{A}_{\perp}\rangle$ as a heatmap in the $z=0$ plane for the same system shown in Figures 2(d)-(f). The nontrivial magnetic field on the edges of the superconducting islands is screened in the bulk. The parameters are chosen such that the second harmonic ($2\omega_d$) term of the Hamiltonian in Equation \eqref{eq:perturbedhamiltonian} is negligible. The simulated Rabi-Chevron pattern in Figure \ref{fig:londonrabi}(b) is given by computing $\mathcal{A}_{1,\mathrm{TLS}}$ at a range of detunings, to compute the excited state population as a function of time and $\delta / \omega_q$. 
\section{Outlook}\label{sec:outlook}
This study examines a treatment of superconductors with non-relativistic scalar electrodynamics, where by leveraging a multimode approximation to solve an effective many-body boson problem, we can, under a single unified physical framework, simulate two important electromagnetic responses of superconducting circuits: the Meissner effect and Rabi oscillations. Our framework enables calculations of spatially resolved electromagnetic observables for systems of superconductors arranged into arbitrary geometries and bypasses the need to resolve the microscopic degrees of freedom in a superconductor while still retaining the core physics of its quantum mechanical interactions with external electromagnetic perturbations. \\
\indent
Our numerical simulation was conducted under a weak drive and negligible dynamic backaction approximation, which allows for the equations of motion to be linearized and for the dynamics to be simulated without re-solving for the exact vector potential at every time step. Although this still allows us to capture the unification of both these electromagnetic responses, we leave a complete dynamical simulation with higher-order dynamic light-matter interactions to future work.\\
\indent
The theory and methods presented in this paper to model a simple system can be extended to larger and more complex geometries with more sophisticated numerical techniques. Future directions include scaling up the geometry with increasingly tight numerical precision of the converged spatial mode solutions. Nevertheless, the quantum degrees of freedom do not scale with the physical size of the system, representing a practical improvement in the ability to model the Meissner-Rabi response compared to a microscopic all-electron approach. The approach considered is general in its ability to model bulk screening effects and spatially resolved Josephson junction dynamics, thus serving as a foundation for the design and understanding of superconducting circuits used by quantum processors.

\section{Acknowledgements}
The authors thank Dung Pham and Zoe Zager for their valuable feedback. Research supported by the U.S. Department of Energy, Office of Basic Energy Sciences, Division of Materials Sciences and Engineering under Award No. DESC0016011 (T.J.M., H.E.T.) and by a National Science Foundation Graduate Research Fellowship under Grant No. DGE-2039656 (T.J.M.).

\nocite{*}

\bibliography{references}

\end{document}


\setcounter{equation}{0}
\setcounter{figure}{0}
\setcounter{table}{0}
\setcounter{page}{1}


\makeatletter
\renewcommand{\theequation}{S\arabic{equation}}
\renewcommand{\thefigure}{S\arabic{figure}}
\renewcommand{\thetable}{S\arabic{table}}

\renewcommand{\bibnumfmt}[1]{[S#1]}
\renewcommand{\citenumfont}[1]{S#1}
\makeatother

\preprint{APS/123-QED}

\title{Supplemental Material:\\Meissner-Rabi response of a superconducting qubit}

\author{Vincent Cai}
\author{Thomas J. Maldonado}
\author{Hakan E. Türeci}
\author{Alejandro W. Rodriguez}
\affiliation{%
Department of Electrical and Computer Engineering, Princeton University, Princeton, NJ 08544, USA}
\date{\today}
\maketitle


\section{Hamiltonian and EOM in Dimensionless Scaled Units\label{sec:level1}}
\noindent
In terms of the dimensionless quantities and operators
\begin{align}
    \frac{\bar{\epsilon}_{ij}}{\epsilon_{ij}} &= \frac{\bar{U}_{ijkl}}{U_{ijkl}} \equiv \frac{2\epsilon_0}{q^2n_\mathrm{s}\xi^2}\\
    \bar{x} &\equiv \frac{x}{\xi}\\
    \bar\nabla &\equiv \xi\nabla \\
    \bar{\phi}_i(\mathbf{x}) &\equiv {\phi}_i(\mathbf{x}){\xi^{\frac{3}{2}}},
\end{align}
the two mode matter Hamiltonian reads
\begin{equation}
    \bar{\mathcal{H}}_0 \equiv
    \frac{2\epsilon_0}{q^2n_s\xi^2}\cdot\mathcal{H}_\mathrm{0}= \sum_{i,j\in\{\mathrm{L,R}\}}\bar{\epsilon}_{ij}b^\dagger_ib^{}_j + \sum_{i,j,k,l\in\{\mathrm{L,R}\}}\bar{U}_{ijkl}b^\dagger_ib^\dagger_jb^{}_kb^{}_l
\end{equation}
with dimensionless coefficients explicitly given by
\begin{align}
    \bar{\epsilon}_{ij} &= \int \bar{\phi}^*_i(\mathbf{\bar{x}})\left(-4\bar{\nabla}^2 - 2\int \Theta(\mathbf{\bar{x}'}) G(\mathbf{\bar{x}},\mathbf{\bar{x}'}) d^3\bar{x}'\right)\bar{\phi}_j(\mathbf{\bar{x}})d^3\bar{x}\\
    \bar{U}_{ijkl}&= \frac{1}{n_\mathrm{s}\xi^3} \int \int \bar{\phi}_i(\bar{\mathbf{x}})\bar{\phi}_j(\bar{\mathbf{x}}')\bar{\phi}_k(\bar{\mathbf{x}}')\bar{\phi}_l(\bar{\mathbf{x}})G(\mathbf{\bar{x}},\mathbf{\bar{x}}')d^3\bar{x}'d^3\bar{x}.
\end{align}
The indicator function $\Theta(\mathbf{x})$ for the piecewise-constant static charge background $\rho_n = -qn_s\Theta$ is defined such that $\Theta(\mathbf{x}) = 1$ inside the superconductor and $\Theta(\mathbf{x}) = 0$  outside. Further defining the following dimensionless scaled values
\begin{align}
    \bar{\mathbf{J}}_{\mathrm{n}}(\mathbf{x},t) &\equiv \frac{\mu_0 q\xi^3}{\hbar}{\mathbf{J}}_{\mathrm{n}}(\mathbf{x},t) \hspace{.2in} \\
    \langle\bar{\mathbf{A}}_\perp\rangle(\mathbf{x},t)&\equiv \frac{q\xi}{\hbar}\langle{\mathbf{A}}_{\perp}\rangle(\mathbf{x},t)
\end{align}
gives the following time-dependent perturbation to the dynamic Hamiltonian
\begin{align}
    \delta\mathcal{\bar{H}}(t) &= 4\sum_{ij}b^\dagger_i b_j \int \bar{\phi}_i^*(\mathbf{\bar{x}}) \left(i \{\bar{\nabla},\langle\bar{\mathbf{A}}_{\perp}\rangle(\mathbf{\bar{x}},t)\}+ \langle\bar{\mathbf{A}}_{\perp}\rangle^2(\mathbf{\bar{x}},t) \right) \bar{\phi}_j({\mathbf{\bar{x}}})d^3\mathrm{\mathbf{{\bar{x}}}}
\end{align}
in dimensionless units. The dimensionless equation of motion for the magnetic vector potential reads
\begin{align}
    \left(\frac{\partial_t^2}{\bar{c}^2} - \bar{\nabla}^2 \right)\langle\mathbf{\bar{A}}_{\perp}\rangle(\mathbf{\bar{x}},t) + \frac{1}{\kappa^2}\frac{1}{n_s\xi^3}\bar{\alpha}(\mathbf{\bar{x}})\mathbf{\langle\bar{A}}_{\perp}\rangle(\mathbf{\bar{x}},t) &= \delta^{(3)}_\perp *\bar{\mathbf{J}}_{\mathrm{n}}(\mathbf{\bar{x}},t)
\end{align}
with  $\bar\alpha(\mathbf{x}) \equiv \xi^3 \bra{\psi_\mathrm{M}} \Psi^\dagger(\mathbf{x},t) \Psi(\mathbf{x},t) \ket{\psi_\mathrm{M}}$, $\bar{c} \equiv c/\xi$, and $\kappa \equiv \lambda_L / \xi$, and
\begin{align}
    \mathcal{A}_{1,\mathrm{TLS}} &= \sum_{n,n'\in\{e,g\}}\ket{n}\bra{n}4i\sum_{ij}b^\dagger_i b_j \int \bar\phi_i^*(\mathbf{\bar{x}})\left\{\bar{\nabla},\mathbf{\bar{A}}_0(\mathbf{\bar{x}})\right\}\bar\phi_j(\mathbf{\bar{x}})d^3\bar{x}\ket{n'}\bra{n'},
\end{align}
where $\langle\mathbf{\bar{A}}_\perp\rangle(\mathbf{x},t) \equiv \mathbf{\bar{A}}_{0}(\mathbf{x})\mathrm{sin}(\omega_dt)$.
\newpage
\section{Derivation of Rabi Oscillations\label{sec:level1}}
\noindent 
Using the definitions in the main text, the TLS Hamiltonian may be decomposed as:
\begin{align} 
    \mathcal{H}_{\mathrm{TLS}} &= \underbrace{\frac{\hbar \omega_d}{2} \sigma_z }_{\mathcal{H}_{\mathrm{TLS},0}} + \underbrace{\left[\mathcal{A}_{1,I}I_2 + \mathcal{A}_{1,x} \sigma_x + \mathcal{A}_{1,y} \sigma_y + \mathcal{A}_{1,z} \sigma_z \right] \sin(\omega_d t) + \frac{\delta}{2}\sigma_z}_{\delta \mathcal{H}_\mathrm{TLS}}
\end{align} 
In the rotating frame
\begin{align}
    U_C(t) &= e^{-i\mathcal{H}_{\mathrm{TLS},0} t/\hbar},
\end{align}
the interaction Hamiltonian reads
\begin{align}
    \mathcal{H}_I(t) &= U_C^\dagger(t)\mathcal{H}_\mathrm{TLS}U_C(t)- i\hbar U_C^\dagger(t) \partial_t{U_C}(t) = e^{i\mathcal{H}_{\mathrm{TLS},0} t/\hbar}\delta\mathcal{H}_\mathrm{TLS} e^{-i\mathcal{H}_{\mathrm{TLS},0} t/\hbar}\\
    &= \left(e^{i\mathcal{H}_{\mathrm{TLS},0} t/\hbar}\left(\mathcal{A}_{1,x} \sigma_x + \mathcal{A}_{1,y} \sigma_y \right) e^{-i\mathcal{H}_{\mathrm{TLS},0} t/\hbar} + \mathcal{A}_{1,z} \sigma_z + \mathcal{A}_{1,I}I_2 \right)\sin(\omega_d t) + \frac{\delta}{2}\sigma_z.
\end{align}
We next use the commutation relation $[\sigma_i, \sigma_j] = 2i \epsilon_{ijk}\sigma_k$ and the Baker-Campbell-Hausdorff formula to compute
\begin{align} 
    e^{i\mathcal{H}_{\mathrm{TLS},0} t/\hbar}\sigma_x e^{-i\mathcal{H}_{\mathrm{TLS},0} t/\hbar} &= \sigma_x \cos(\omega_d t) - \sigma_y \sin(\omega_d t)\\
    e^{i\mathcal{H}_{\mathrm{TLS},0} t/\hbar}\sigma_y e^{-i\mathcal{H}_{\mathrm{TLS},0} t/\hbar} & = \sigma_y \cos(\omega_d t) + \sigma_x \sin(\omega_d t).
\end{align}
Power reduction of the sinusoids together with the rotating wave approximation eliminates the time-dependent (AC) terms to give the effective Hamiltonian
\begin{align}
    \mathcal{H}_{I,\mathrm{eff}}(t) &= \frac{1}{2} \left[ \mathcal{A}_{1,y}\sigma_x - \mathcal{A}_{1,x}\sigma_y + \delta \sigma_z\right].
\end{align}
Using  $\mathrm{exp}(i\theta (\hat{n} \cdot \hat{\sigma})) = \cos(\theta)I + i\sin(\theta) (\vec{n} \cdot \vec{\sigma})$, the effective Hamiltonian reads
\begin{equation}
    U_{I,\mathrm{eff}}(t) \equiv e^{-i\mathcal{H}_{I,\mathrm{eff}}t/\hbar} = e^{i(\vec{n}\cdot \sigma)\Omega_R t/2}
\end{equation}
with
\begin{align}
    \Omega_R &= \frac{1}{\hbar} \sqrt{\mathcal{A}_{1,x}^2 + \mathcal{A}_{1,y}^2+ \delta^2}
\end{align}
the Rabi frequency and 
\begin{equation}
    \vec{n} = \frac{1}{\sqrt{\mathcal{A}_{1,x}^2 + \mathcal{A}_{1,y}^2+ \delta^2}}(\mathcal{A}_{1,y}, -\mathcal{A}_{1,x}, \delta)
\end{equation}
the axis of rotation on the Bloch sphere. The excited state population from the main text is given by
\begin{equation}
    |{\bra{e}U_{I,\mathrm{eff}}(t)\ket{g}}|^2 = |\bra{e}(\vec{n}\cdot \vec{\sigma})\ket{g}|^2 \sin^2(\Omega_R t/2) = \left(\frac{\mathcal{A}_{1,x}^2 + \mathcal{A}_{1,y}^2}{\mathcal{A}_{1,x}^2 + \mathcal{A}_{1,y}^2+ \delta^2}\right)\frac{1-\cos(\Omega_R t)}{2}.
\end{equation}